\documentclass[11pt,a4paper]{article}
\usepackage[margin=1in]{geometry}
\usepackage[T1]{fontenc}
\usepackage{lmodern}
\usepackage[UKenglish]{babel}
\usepackage{mathtools,amssymb,amsthm}
\usepackage{microtype,graphicx,xcolor}
\usepackage{comment,enumitem}
\usepackage[font=small,labelfont=bf]{caption}
\usepackage[hidelinks]{hyperref}
\usepackage[nameinlink,noabbrev]{cleveref}
\newtheorem{theorem}{Theorem}[section]
\newtheorem{lemma}[theorem]{Lemma}
\newtheorem{proposition}[theorem]{Proposition}
\theoremstyle{definition}
\newtheorem{claim}[theorem]{Claim}

\newcommand{\OPT}{\operatorname{OPT}}
\newcommand{\opt}{\operatorname{opt}}
\newcommand{\Mopt}{M_{\mathrm{OPT}}}
\newcommand{\Ms}{M^{\star}}
\newcommand{\Cs}{C^{\star}}
\DeclareMathOperator{\diam}{diam}

\title{Optimal Deterministic Online Matching and Transportation in Doubling Spaces}
\author{Syamantak Das\textsuperscript{1}\qquad Sharath Raghvendra\textsuperscript{2}\\[0.6em]
  {\small\textsuperscript{1}Department of Computer Science and Engineering,}\\
  {\small Indraprastha Institute of Information Technology Delhi, New Delhi, India}\\[0.4em]
  {\small\textsuperscript{2}Department of Computer Science,}\\
  {\small North Carolina State University, Raleigh, NC, USA}}
\date{}
\hypersetup{
  pdftitle={Optimal Deterministic Online Matching and Transportation in Doubling Spaces},
  pdfauthor={Syamantak Das and Sharath Raghvendra},
  pdfsubject={Online matching and transportation in doubling spaces},
  pdfkeywords={online transportation, metric bipartite matching, doubling dimension, padded decompositions},
  pdfcreator={LaTeX}
}

\begin{document}

\maketitle
\begin{abstract}
In the online metric transportation problem, $n$ servers are distributed among $k$ distinct locations in a metric space. Requests arrive one at a time, and each request must be immediately and irrevocably assigned to an available server, incurring a cost equal to the distance between the request and the server. The objective is to minimize the total assignment cost. We prove that the deterministic Robust Matching (RM) algorithm (Raghvendra, APPROX 2016) achieves a competitive ratio of $O(k^{1-1/d})$ when the metric space has doubling dimension $d$, where $d>1$ is an integer constant. This bound is asymptotically optimal: every deterministic algorithm has a worst-case competitive ratio of $\Omega(k^{1-1/d})$, even when each location hosts exactly one server. For $d=1$, our analysis yields a competitive ratio of $O(\log^2 k)$. Our result yields the following consequences.

\emph{Online metric matching.} When there are $n$ server locations, each hosting exactly one server, we obtain an $O(n^{1-1/d})$ competitive ratio for $d > 1$, improving the previous $O(n^{1-1/d}\log^2 n)$ bound of Nayyar and Raghvendra (FOCS 2017).

\emph{Online metric transportation.} We obtain the first deterministic competitive ratio for bounded doubling spaces that is sublinear in the number ($k$) of distinct server locations, improving on the linear dependence on $k$ in the best previously known deterministic guarantees (Harada and Itoh, ICALP 2025; Arndt, Moseley, Pruhs, and Uetz, SOSA 2026).

At the heart of our analysis is a previously unknown property that relates the execution of the Robust Matching algorithm to the spatial distribution of edges in an optimal matching. We use this property to construct a hierarchical charging scheme that eliminates the additional $\log^2 n$ factor in the previous analysis of the RM algorithm.
\end{abstract}
\medskip
\section{Introduction}
In the \emph{online metric transportation problem}, we are given a set $S_0$ of $k$ server locations in a metric space. Each location $x\in S_0$ contains $c(x)$ servers, where $c(x)$ is a positive integer and $\sum_{x\in S_0}c(x)=n$. A sequence of $n$ requests arrives one at a time. Upon its arrival, each request must be immediately and irrevocably assigned to an unused server, incurring a cost equal to the distance between their locations. The objective is to minimize the total assignment cost. When each location contains a single server, the problem reduces to \emph{online metric matching}.
The standard measure of performance is the {\it competitive ratio}. An algorithm is $c$-competitive if, for every request sequence, its total cost is at most $c$ times the cost of an optimal offline solution that knows the entire sequence in advance. In the adversarial setting, the adversary chooses both the request locations and their arrival order. 

\noindent{\bf Online Metric Matching.} In 1991, Kalyanasundaram and Pruhs~\cite{kp1993} and, independently, Khuller, Mitchell, and Vazirani~\cite{kmv1994} presented the Permutation algorithm for online metric matching. The algorithm uses an optimal matching of the requests seen so far to guide each irrevocable assignment and achieves a competitive ratio of $2n-1$ in every metric space. This ratio is worst-case optimal for deterministic algorithms over all metric spaces, leaving open the possibility of better guarantees in spaces of fixed doubling dimension $d$. For integer $d\ge 2$, the worst-case lower bound for deterministic algorithms in such spaces is $\Omega(n^{1-1/d})$~\cite{nayyar2017}. For $d=1$, this expression yields only a constant. On the line, Peserico and Scquizzato~\cite{peserico2023} proved the stronger lower bound of $\Omega(\sqrt{\log n})$, even for randomized algorithms.

Much of the effort to improve on the $2n-1$ bound for general metrics has focused on the line metric~\cite{koutsoupias2004}. In 2014, Antoniadis, Barcelo, Nugent, Pruhs, and Scquizzato~\cite{antoniadis2014} obtained the first sublinear bound for deterministic online matching on the line, achieving a competitive ratio of $O(n^{0.59})$. In a major breakthrough, Nayyar and Raghvendra~\cite{nayyar2017} obtained the first polylogarithmic bound by analyzing the Robust Matching (RM) algorithm introduced by Raghvendra~\cite{raghvendra2016}.

For a fixed parameter $t>1$, the RM algorithm maintains an auxiliary matching $M^{\ast}$ that it can revise as requests arrive. When a request $r$ arrives, RM chooses an augmenting path $P$ of minimum $t$-net cost from $r$ to a free server $s$. It augments $M^{\ast}$ along $P$ and irrevocably assigns $r$ to $s$ in the online matching. For fixed $t>1$, Nayyar and Raghvendra~\cite{nayyar2017} showed that RM
is $O(\log^2 n)$-competitive on the line and $O(n^{1-1/d}\log^2 n)$-competitive
in metrics of fixed doubling dimension at most $d>1$.
Raghvendra~\cite{raghvendra2018} later proved a tight $O(\log n)$ bound
for RM on the line. For fixed integers $d\ge 2$, the doubling-metric
bound is within a factor of $\log^2 n$ of the deterministic lower bound.

Online metric matching has also been studied under other models, including randomized algorithms against an oblivious adversary~\cite{bansal2007}, random arrival orders~\cite{raghvendra2016}, and stochastic settings in which requests are drawn independently from a known distribution~\cite{gupta2019}.

\noindent{\bf Online Transportation Problem:} Kalyanasundaram and Pruhs~\cite{kp2000} introduced the online transportation
problem in 1995. A central goal is to bound the competitive ratio in terms
of the number $k$ of distinct server locations, even when their total
capacity $n$ is arbitrarily large. The Permutation algorithm illustrates
why this distinction matters. Although it is worst-case optimal for online
matching, its competitive ratio remains $2n-1$ even when all $n$ servers
occupy just four locations on the line~\cite{nicoletti2026}. The best-known
lower bound for deterministic online transportation in general metrics is
$2k-1$, inherited from online matching~\cite{kp1993,kmv1994}. In 1998,
Kalyanasundaram and Pruhs~\cite{Kalyanasundaram1998} conjectured that a deterministic
algorithm can attain this bound. Their conjecture remains open.

In general metrics, Nayyar and Raghvendra~\cite{nayyar2017} showed that RM
is $O(k\log^2 n)$-competitive. More recent work established
capacity-independent $O(k)$ guarantees for online
transportation~\cite{harada2025,arndt2026,seth2026,jeang2026}.
In particular, Seth, Das, and Raghvendra~\cite{seth2026} proved that RM
itself achieves such a guarantee. These bounds remain linear in $k$ even
when the server locations have bounded doubling dimension. When the metric
induced by the server locations has doubling dimension at most $d$, for
fixed $d>1$, the earlier analysis of Nayyar and Raghvendra~\cite{nayyar2017}
gives RM a competitive ratio of $O(k^{1-1/d}\log^2 n)$. The exponent of
$k$ is then strictly less than one, but the factor of $\log^2 n$ still
depends on the total capacity. This raises the following question.

\begin{quote}
\emph{Can a deterministic algorithm exploit bounded doubling dimension
to achieve a competitive ratio that is both sublinear in $k$ and
independent of $n$?}
\end{quote}


\noindent\textbf{Our results.}
We give a new analysis of RM that bounds its competitive ratio in terms of the number of distinct server locations and the doubling dimension of the metric space. 

\begin{theorem}\label{thm:main}
Fix constants $d\ge1$ and $t>1$. Suppose the requests and servers are embedded in a metric space $X$ of doubling dimension at most $d$. Let $S_0$ be the set of $k$ distinct server locations, with arbitrary positive integer capacities. For every request sequence of length at most the total capacity, RM with parameter $t$ has competitive ratio
\[
\begin{cases}
  O(\log^2 k)    & \text{if } d = 1, \\
  O(k^{1-1/d})   & \text{if } d > 1.
\end{cases}
\]
\end{theorem}

\noindent\emph{Online metric matching.}
For $n$ servers and fixed $d>1$, Theorem~\ref{thm:main} improves the
competitive ratio of RM from $O(n^{1-1/d}\log^2 n)$~\cite{nayyar2017}
to $O(n^{1-1/d})$. For every fixed integer $d\ge 2$, RM therefore achieves the optimal
deterministic competitive ratio up to constant factors: our analysis matches the
$\Omega(n^{1-1/d})$ lower bound~\cite{nayyar2017}.

\noindent{\it Online metric transportation.}
For fixed $d>1$, the earlier bound of $O(k^{1-1/d}\log^2 n)$ for
RM~\cite{nayyar2017} exploited the geometry of the server locations
but retained a dependence on the total capacity $n$. More recent
deterministic algorithms achieved capacity-independent $O(k)$ guarantees
in general metrics~\cite{harada2025,arndt2026,seth2026,jeang2026}.
These guarantees remain linear in $k$ even when the metric space has a bounded doubling dimension. Theorem~\ref{thm:main} gives the
first deterministic guarantee in bounded doubling spaces that is both
independent of capacity and sublinear in $k$. For every fixed integer
$d\ge 2$, the $O(k^{1-1/d})$ bound is optimal up to a constant factor.

\noindent\textbf{Our techniques.}
Nayyar and Raghvendra~\cite{nayyar2017} bound the cost of RM's online
matching by charging it to optimal matching edges inside a collection
of balls, which we call \emph{optimal balls}. Each ball contains optimal
edges of sufficient total length to support the online matching cost assigned to it.
Their analysis partitions the requests into $O(\log n)$ classes of
comparable net cost and, within each class, groups the optimal balls
by radius into $O(\log n)$ scales. For fixed $d>1$, they bound the
total charge from any one class at any one scale by $O(k^{1-1/d})$
times the optimal matching cost. Summing over net-cost classes incurs one factor
of $\log n$, and summing over radius scales incurs another $\log n$ factor.

\begin{figure}[htbp]
  \centering
  \includegraphics[width=.37\linewidth]{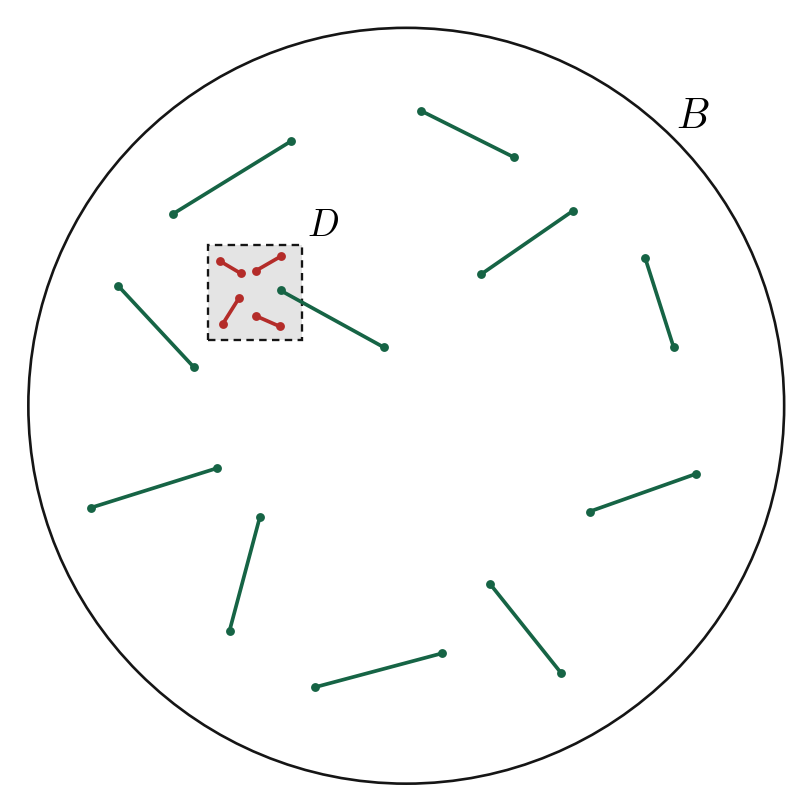}
  \caption{Core exclusion in an optimal ball $B$ containing $k_B$ distinct server locations. Both endpoints of each red edge lie in the grey core $D$. The online cost assigned to $B$ is at most $O(k_B^{1-1/d})$ times the total green edge costs, including the full length of the edge crossing the boundary of $D$.}
  \label{fig:rm-core-exclusion}
\end{figure}

We make two contributions to this analysis. First, we identify new structural properties of RM and use them to prove a \emph{core-exclusion lemma}. For each optimal ball $B$, we may choose any region $D$ of diameter at most a fixed fraction of the radius of $B$ as its \emph{excluded core}. Even after discarding all optimal edges in $B$ with both endpoints in $D$, we can charge the online cost assigned to $B$ to the remaining optimal edges. Figure~\ref{fig:rm-core-exclusion} shows a green edge crossing the boundary of $D$. It remains eligible for a charge because one endpoint lies outside the core. If $B$ contains $k_B$ distinct server locations, each remaining edge receives a charge of at most $O(k_B^{1-1/d})$ times its cost. This bound accounts for all requests assigned to $B$ simultaneously,
regardless of their net-cost class, eliminating the factor of $\log n$
that the earlier analysis incurs by summing over classes.

The remaining challenge in charging online matching to optimal matching is that overlapping optimal balls of widely different radii can charge the same optimal edge.
Our second contribution is a hierarchical charging argument that bounds the total charge to each edge in the optimal matching by $O(k^{1-1/d})$. We sketch this argument for the Euclidean space. 

\begin{figure}[htbp]
  \centering
  \includegraphics[width=\linewidth]{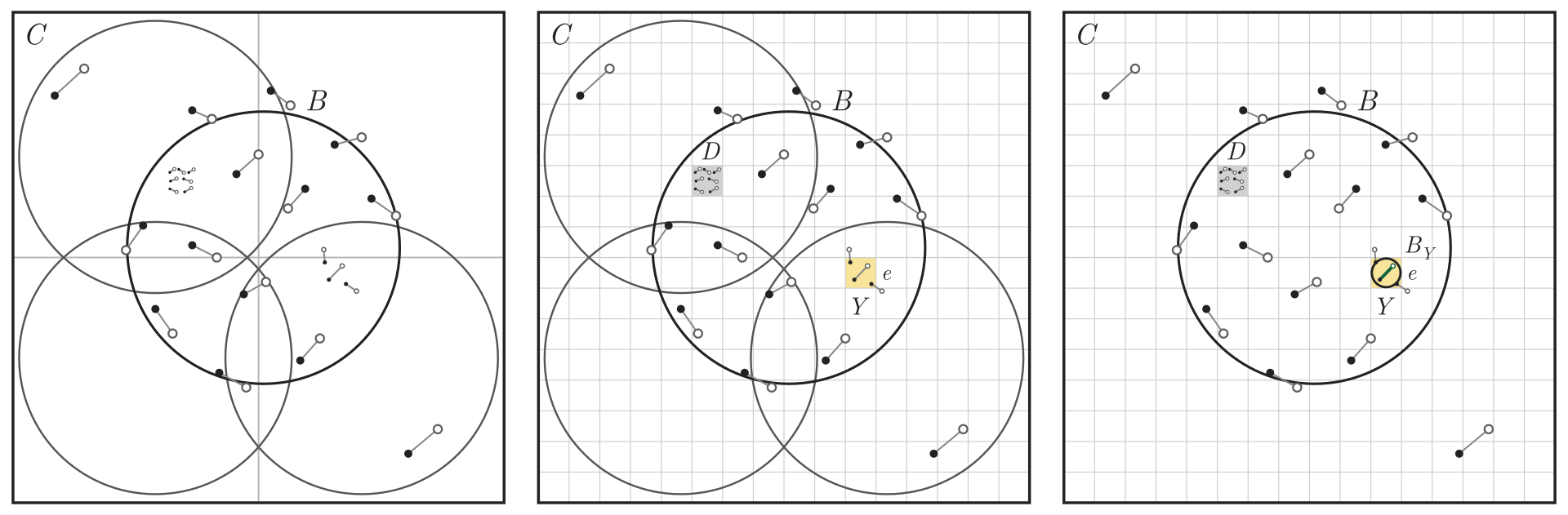}
  \caption{Hierarchical charging in a quadtree cell $C$ with $k'$ distinct server locations. Filled and open dots denote server locations and matched requests. \emph{Left:} Four optimal balls assigned to $C$. \emph{Middle:} The grey descendant $D$ contains the most server locations; every other descendant at this depth has at most $k'/2$. Here $Y$ has three of the $24$ locations. \emph{Right:} The green edge $e$ lies in both $B$ and $B_Y$ and is charged at both scales.}
  \label{fig:rm-quadtree-charging}
\end{figure}

In Euclidean space, we build a randomly shifted quadtree. For each optimal ball $B$, its radius determines a quadtree level at which the cell side length is within a constant factor of that radius. If $B$ overlaps with a cell boundary at this level, we discard it. Otherwise, we assign $B$ to the cell containing it. Each cell receives $O(1)$ balls. We choose the level so that, over the random shift, each ball is retained with probability at least $1/2$. Thus, in expectation, the retained balls account for at least half of the online cost assigned to all optimal balls. Figure~\ref{fig:rm-quadtree-charging}(left) shows four optimal balls assigned to the same cell $C$.

To charge the online cost assigned to $C$ to the optimal matching, we consider its descendants a constant number $h$ levels below it. Let $C$ have $k'$ points. We choose $h$ large enough that each such descendant satisfies the core-exclusion lemma's diameter bound for every ball assigned to $C$. Among these descendants, we choose the one containing the most distinct server locations and use it as the common excluded core $D$ for all balls assigned to $C$. 
In Figure~\ref{fig:rm-quadtree-charging} (middle), the grey cell $D$ has the most server locations. Since $C$ contains $k'$ distinct server locations, the charge to an optimal edge at $C$ is at most $O\bigl((k')^{1-1/d}\bigr)$ times its cost. Since such an edge has at least one endpoint outside $D$, it can receive a further charge $h$ or more levels below $C$ only if both its end points are within another descendant $Y \neq D$ at depth $h$. Since $Y$ has fewer points than $D$, we can conclude that $Y$ has at most $k'/2$ server locations. Figure 2 (right) shows the same edge $e$ charged by $B$ at $C$ and by $B_Y$ at the yellow descendant $Y$. The charge at $Y$ is therefore at most $O\bigl((k'/2)^{1-1/d}\bigr)$ times the cost of $e$. Grouping levels by depth modulo $h$, we bound the successive charges in each group by a geometric series with ratio $2^{-(1-1/d)}<1$ for fixed $d>1$. Thus, the hierarchical charging argument removes the remaining $\log n$ factor incurred by summing over the radius scales of the optimal balls.

For bounded doubling dimension, we use the same argument with a random hierarchically separated tree ($2$-HST) on server locations. The role of HSTs here in unusual. Random HSTs underlie randomized online matching against an oblivious adversary~\cite{bansal2007} and the $O(\log n)$ guarantee of Gupta and Lewi~\cite{gupta12} in bounded doubling metrics. RM remains deterministic in the original metric. The HST is sampled after its entire execution is fixed, solely to charge its cost to the optimal matching.

\section{Notations and Preliminaries}
\noindent\textbf{Requests, server sites, and copies.}
Write $(X,d)$ for the ambient metric, $S_0\subseteq X$ for the set of $k$ server sites, and $c(x)$ for the capacity of site $x$. Let $r_1,\ldots,r_n$ denote the requests in arrival order. We assume throughout that $\sum_{x\in S_0}c(x)=n$. 
We represent site $x$ by $c(x)$ labelled server copies at $x$. Let $S$ be the set of copies and $R=\{r_1,\ldots,r_n\}$ the set of labelled requests. Thus $|S|=|R|=n$. The labels distinguish vertices even if they share a location. In the complete bipartite graph on $R$ and $S$, a matching is a set of edges with pairwise disjoint endpoints. A matching covering the arrived requests gives a feasible assignment because it uses each server copy at most once.

\noindent\textbf{Matching cost.}
For an edge $e=(r,s)$ let $w(e)=d(r,s)$, and for any collection of edges $F$ let $w(F)=\sum_{e\in F}w(e)$. Fix a minimum-cost perfect matching $\Mopt$ and write $\OPT=w(\Mopt)$. Write $\operatorname{opt}(r)$ for the site of the server copy matched to $r$ in $\Mopt$. For $U\subseteq X$, let
\begin{equation}\label{eq:nu}
\nu(U)=\sum_{\substack{(r,s)\in\Mopt\\r,s\in U}} w(r,s).
\end{equation}
The sum counts labelled edges, including distinct edges with the same endpoint locations. In particular, $\nu(X)=\OPT$. For two sets $B,D$, the difference $\nu(B)-\nu(B\cap D)$ counts the full weight of each optimum edge in $B$ with at least one endpoint outside $D$.

\noindent\textbf{Alternating paths.}
An alternating path for a matching alternates between edges outside and inside the matching. A server copy is free if it is unmatched. An augmenting path is an alternating path from an unmatched request to a free server. Taking the symmetric difference of a matching with the edges of such a path matches one more request.

We will also compare a matching $\Ms$ of the requests in an arrival prefix with $\Mopt$. For each unarrived request $g$, the component of $\Mopt\triangle \Ms$ starting at $g$ is a path. Traversed from $g$, it follows an optimum edge forward and an edge of $\Ms$ backward in alternation, ending at a server free in $\Ms$. At a fixed prefix, such paths from distinct unarrived requests are vertex-disjoint on labelled copies.

\noindent\textbf{Balls and doubling dimension.}
Write $B(x,r)=\{z\in X:d(x,z)\le r\}$ for a closed ball, and $\diam(U)=\sup_{x,z\in U}d(x,z)$ for the diameter of a nonempty set $U\subseteq X$. Set $\diam(\varnothing)=0$. The ambient space $X$ has doubling dimension at most $d$ if every ball $B(x,L)$ with $x\in X$ and $L>0$ can be covered by at most $2^d$ balls of radius $L/2$ centred in $X$. We take $d\ge1$. We use the following packing bound. Suppose $Z\subseteq B(x,L)\cap S_0$ with $x\in S_0$, and distinct points of $Z$ are at distance at least $\sigma>0$. Then
\begin{equation}\label{eq:packing}
 |Z|\le\max\{1,(8L/\sigma)^d\}.
\end{equation}

\section{Robust Matching Algorithm for Online Transportation}\label{sec:rm}

Fix $t>1$. For an augmenting path $P$ with respect to a matching $N$, its \emph{$t$-net cost} is
\begin{equation}\label{eq:t-net-cost}
\phi_t(P;N)=t\,w(P\setminus N)-w(P\cap N).
\end{equation}

\noindent \textbf{Algorithm.}
The Robust Matching algorithm (RM) of Raghvendra~\cite{raghvendra2016} maintains an online
matching $M_i$ and an auxiliary matching $\Ms_i$ after the arrival of the first $i$ requests.
Initially, $M_0=\Ms_0=\varnothing$. When request $r_i$ arrives, RM performs the following
steps.

\begin{enumerate}
\item Find an augmenting path $P_i$ from $r_i$ to a free server copy $s_i$
of minimum $t$-net cost with respect to $\Ms_{i-1}$, breaking ties
in a fixed order.

\item Augment the auxiliary matching along $P_i$, setting $\Ms_i=\Ms_{i-1}\triangle P_i$.

\item Match $r_i$ irrevocably to $s_i$, setting $M_i=M_{i-1}\cup\{(r_i,s_i)\}$.
\end{enumerate}

Both matchings use the same new server copy $s_i$. Consequently, $M_i$ and $\Ms_i$ have the
same set of free server copies after each arrival.
Let $\phi_i=\phi_t(P_i;\Ms_{i-1})$ and let $M=M_n$ be the online matching. Each $\phi_i$ is
nonnegative \cite{raghvendra2016,nayyar2017}.

\begin{proposition}[\cite{raghvendra2016,nayyar2017}]\label{prop:rm-opt-bounds}
At every phase $i$, the following bounds hold.
\begin{align}
  w(\Ms_i)&\le t\,w(\Mopt)\tag{P1}\label{eq:rm-P1}\\
  0\le\phi_i&\le t\,w(\Mopt)\tag{P2}\label{eq:rm-P2}
\end{align}
\end{proposition}

\begin{lemma}[\cite{raghvendra2016}]\label{lem:net-cost-bridge}
The $t$-net costs of the augmenting paths satisfy
\begin{equation}\label{eq:net-cost-bridge}
\sum_{i=1}^n\phi_i
  \ge \frac{t-1}{2}\,w(M)+\frac{t+1}{2}\,w(M_{\mathrm{OPT}}).
\end{equation}
\end{lemma}

It therefore suffices to bound the sum of the $t$-net costs over all requests. Call $r_i$
\emph{easy} if $\phi_i\le16t\,d(r_i, \opt(r_i))$ and \emph{hard} otherwise. Since the edges $(r_i, \opt(r_i))$ are
distinct, the easy requests contribute at most $16t\,\OPT$ in total.

The hard requests with $\phi_i<\OPT/n$ contribute at most $\OPT$ in total. Let
$H$ be the set of indices of the remaining hard requests. Following~\cite{nayyar2017}, we
group requests of comparable net cost as follows. 

\medskip
\noindent\textbf{Net-cost classes.}
If $\OPT=0$, (P2) and Lemma~\ref{lem:net-cost-bridge} give
$w(M)=0$. Assume henceforth that $\OPT>0$.
We partition the remaining requests into classes according to their
net costs. For each integer $j\ge0$, let
\[
\lambda_j:=2^j\OPT/n,
\qquad
H_j:=\{i\in H:\lambda_j\le\phi_i<2\lambda_j\}.
\]
Every request indexed by $H$ has net cost at least $\OPT/n$ and,
by (P2), at most $t\,\OPT$. Thus these classes partition $H$, and
only classes with $0\le j\le\lfloor\log_2(tn)\rfloor$ can be
nonempty. There are therefore $O(\log n)$ classes for fixed $t$.

\medskip
\noindent\textbf{Clusters.}
Fix a nonempty class $H_j$ and set $a:=\lambda_j/t$.
We partition its requests into clusters, each represented by a
server site. Process the requests indexed by $H_j$ in their arrival
order. When considering $r_i$, proceed as follows.
\begin{itemize}
  \item If an existing cluster $C$ has representative $u_C$ satisfying
  $d(\operatorname{opt}(r_i),u_C)\le a/8$, add $i$ to the first
  such cluster in the order of creation.
  \item Otherwise, create a new cluster $C=\{i\}$ and set
  $u_C:=\operatorname{opt}(r_i)$.
\end{itemize}
For each cluster $C$, let $r_h$ be its earliest request. Its
representative is $u_C=\operatorname{opt}(r_h)$, and we associate
$C$ with the auxiliary matching $\Ms_{h-1}$ maintained just before
$r_h$ arrives. The construction gives the following two properties.
\begin{enumerate}
  \item Distinct representatives are more than $a/8$ apart.
  For every $i\in C$, the site $\operatorname{opt}(r_i)$ is within
  $a/8$ of $u_C$. Moreover, since $i\in H$,
  $
  d(r_i,\operatorname{opt}(r_i))
  <\frac{\phi_i}{16t}<\frac{a}{8},
  $
  implying $d(r_i,u_C)<a/4$.

  \item Every request indexed by $C$ is unarrived, and hence
  unmatched, in $\Ms_{h-1}$.
\end{enumerate}

\medskip
\noindent\textbf{Optimal paths.}
We associate each request in a cluster with an alternating path
containing edges of the optimal matching. 
Consider a cluster $C$ whose earliest request is $r_h$.
Since $M_{\mathrm{OPT}}$ is a perfect matching on all the requests, the graph with edge set
$M_{\mathrm{OPT}}\triangle \Ms_{h-1}$ consists of alternating
cycles and augmenting paths, with one path for each request
unmatched in $\Ms_{h-1}$.
For each $i\in C$, define its \emph{optimal path} $Q_i$ to be
the path starting at $r_i$ in this graph.
It alternates between optimal and auxiliary edges and ends at a
server copy free in $\Ms_{h-1}$. This along with fact that all requests in $C$ are unmatched in $M_{h-1}^{\star}$ in this same auxiliary
matching gives the following. 

\begin{proposition}[Disjoint optimal paths]
\label{prop:optimal-path-disjointness}
For a fixed cluster $C$, the paths $Q_i$, $i\in C$, are pairwise
vertex-disjoint on labelled requests and server copies.
\end{proposition}

For each $i\in C$, define
$
\rho_i:=\max_{z\in V(Q_i)}d(u_C,z)
$ to be the \emph{reach} of $Q_i$.
The ball $B(u_C,\rho_i)$ contains the entire path, including
every optimal edge on it.

We next give a lower bound on the reach.
Let $s$ be the terminal server copy of $Q_i$.
Since $s$ was free just before $r_h$ arrived, the direct edge
$(r_h,s)$ was an available augmenting path. RM's choice of a
minimum-net-cost path therefore gives
$t\,d(r_h,s)\ge\phi_h\ge\lambda_j=ta$.
Together with $d(r_h,u_C)<a/4$, this implies
$\rho_i\ge d(u_C,s)\ge d(r_h,s)-d(r_h,u_C)>3a/4$.
Finally, if $z$ attains the maximum defining $\rho_i$, then
$d(r_i,z)\ge\rho_i-d(r_i,u_C)>\rho_i-a/4>2\rho_i/3$.

\noindent\textbf{Optimal balls.}
For each integer $\ell$, set $r=2^\ell$. A path belongs to scale $r$ if its reach lies in
$[r,2r)$. For each group $C$, define
$
 C_r=\{i\in C:r\le\rho_i<2r\}.
$
For a fixed $r$, order the nonempty sets $C_r$ from all net-cost
classes by non-increasing cardinality, breaking ties by increasing
$\min C_r$. Initially, all sets are unassigned.
At each step, let $\Cs_r$ be the first unassigned set in this
order, and let $c_B$ be the representative site of its cluster.
Group $\Cs_r$ with every other unassigned set $C_r$ satisfying
$d(u_C,c_B)\le r/4$. Mark all sets in this group as assigned
and repeat until every set at scale $r$ has been assigned.

\begin{figure}[t]
  \centering
  \includegraphics[width=\linewidth]{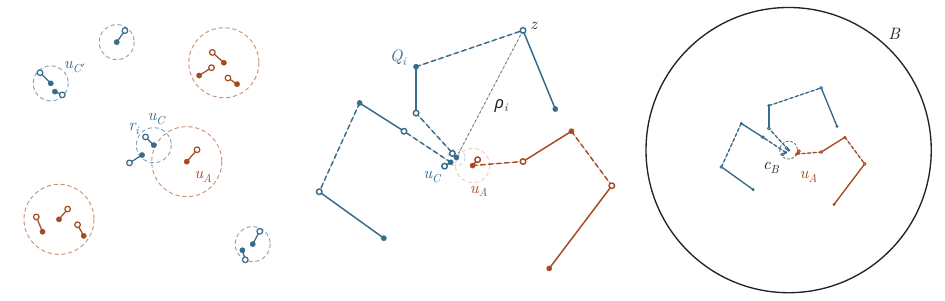}
  \caption{From net-cost classes to an optimal ball.
\emph{Left:} Blue and orange denote $H_j$ and $H_{j+1}$; segments
join requests (open circles) to optimal servers (filled dots).
Within $H_j$, a request joins the first cluster whose representative
is within $a_j/8$ of its optimal server, or starts a new cluster
at that server; $a_j=\lambda_j/t$.
The neighbourhoods of $A$ and $C$ overlap.
\emph{Middle:} Two optimal paths start in $C$, one in $A$.
Solid edges are optimal; dashed edges are auxiliary.
The farthest vertex $z$ of $Q_i$ from $u_C$ gives $\rho_i=d(u_C,z)$.
\emph{Right:} All three reaches lie in $[r,2r)$ and
$d(u_C,u_A)\le r/4$. Selecting the largest remaining set $C_r$
groups it with $A_r$, giving $c_B=u_C$ and radius $4r$.}
  \label{fig:clusters-optimal-ball}
\end{figure}

For each group formed at scale $r$, let $B$ denote the ball
centred at $c_B$ with radius $r_B:=4r$. We call it an
\emph{optimal ball}. Let $G_B$ be the union of the sets $C_r$
in this group, and let $S_B$ be the set of their distinct
representative sites. We write
$
q_B:=|\Cs_r|, m_B:=|S_B|.
$
and the total net cost of 
requests indexed by $G_B$ as
$
\Phi_B:=\sum_{i\in G_B}\phi_i.
$
Figure~\ref{fig:clusters-optimal-ball} illustrates the construction.

For $i\in G_B$ and its cluster $C$, every vertex
$z\in V(Q_i)$ satisfies
$d(c_B,z)\le d(c_B,u_C)+\rho_i<r/4+2r<r_B$.
Thus the ball contains every path indexed by $G_B$, including
the $q_B$ vertex-disjoint paths indexed by $\Cs_r$
(Proposition~\ref{prop:optimal-path-disjointness}).
The maximum-cardinality choice of $\Cs_r$ also gives
$|C_r|\le q_B$ for every set contributing to $G_B$. 

\begin{claim}\label{clm:optimal-ball-separation}
Distinct optimal balls $B$ and $B'$ of the same radius $r_B$
satisfy
$S_B\cap S_{B'}=\varnothing$, $d(c_B,c_{B'})>r_B/16$.
\end{claim}

\begin{proof}
Suppose $B$ was constructed before $B'$, and set $r:=r_B/4$.
Every set $C_r$ in the group defining $B'$ was unassigned when
$B$ was constructed. The grouping rule therefore implies
$d(u_C,c_B)>r/4$ for every such set. Thus every site in
$S_{B'}$ is farther than $r/4$ from $c_B$, whereas every site
in $S_B$ is within $r/4$. This proves disjointness.
Since $c_{B'}\in S_{B'}$, the centre-separation bound follows.
\end{proof}

Each index in $H$ occurs in exactly one set $C_r$, and each
such set enters exactly one group. Hence the sets $G_B$
partition $H$. Summing their weights and using the bounds
for the requests outside $H$ yields
\begin{equation}
\sum_B\Phi_B=\sum_{i\in H}\phi_i,\qquad
\sum_{i=1}^{n}\phi_i\le (16t+1)\,\mathrm{OPT}+\sum_B\Phi_B.
\label{eq:ball-conservation}
\end{equation}

\begin{lemma}[Core Exclusion property]\label{lem:optimal-balls}
Fix $t>1$. Suppose the ambient metric space $X$ has doubling
dimension at most $d\ge1$, and set $\eta_t:=1/[32(2t+1)]$.
There is a constant $K_0 >0$, depending only on $d$ and $t$, such that
every optimal ball $B$ of radius $r_B$ and every $D\subseteq X$
with $\diam(D)\le\eta_t r_B$ satisfy
\begin{align}
\Phi_B
&\le K_0\,m_B^{\,1-1/d}
   \bigl[\nu(B)-\nu(B\cap D)\bigr]
&&\text{if }d>1,
\label{eq:optimal-ball-bound}\\
\Phi_B
&\le K_0\,\log_2(2m_B)
   \bigl[\nu(B)-\nu(B\cap D)\bigr]
&&\text{if }d=1.
\label{eq:optimal-ball-bound-d1}
\end{align}
More generally, the bounds hold whenever the packing
estimate~\eqref{eq:packing} holds with exponent $d$.
\end{lemma}

\subsection{Improvement over the analysis of Nayyar and Raghvendra.}

\textbf{(a) From ball weights to online cost.} Fix $d>1$, and let $k$ be the number of distinct server sites.
By Lemma~\ref{lem:net-cost-bridge}, once the easy requests and the requests of net cost below
$\OPT/n$ have been accounted for, it suffices to bound the sum of the ball weights by
$O(k^{1-1/d})\,\OPT$. For online matching, Nayyar and Raghvendra~\cite{nayyar2017}
obtained a competitive ratio of $O(n^{1-1/d}\log^2 n)$. One logarithmic factor comes from
summing over the net-cost classes. Taking $D$ empty in Lemma~\ref{lem:optimal-balls} gives
$\Phi_B\le K_0 m_B^{1-1/d}\nu(B)$. This single bound covers all net-cost classes
represented in $B$ and removes the first logarithmic factor.

\noindent
\textbf{(b) From local optimal cost to a bound across scales.} An optimal edge can lie in
balls at many radius scales, so summing their local bounds can charge the same edge
repeatedly. Lemma~\ref{lem:optimal-balls} lets us exclude a region $D$ of small diameter and
still bound the entire weight of $B$ using the optimal edges that remain. Section~4 chooses
$D$ to be a descendant of the current cell with the most server sites at a prescribed finer
level. An edge charged in the current cell cannot lie wholly in $D$. If a finer cell charges
it again, then, within the same class of levels, that cell contains at most half as many
server sites. The local factors therefore decrease geometrically along the charges to each
edge. Summing these charges removes the second logarithmic factor and gives the desired
$O(k^{1-1/d})$ bound on the competitive ratio. Section~5 proves Lemma~\ref{lem:optimal-balls}.

\section{Online transportation in Euclidean space}\label{sec:geometric-analysis}

We first prove the competitive ratio in $\mathbb R^d$. We assign optimal balls to cells of a randomly shifted quadtree and retain at least half their weight in expectation. In each cell, Lemma~\ref{lem:optimal-balls} lets us exclude one descendant when charging the retained balls to the optimal matching. We subsequently show how to extend the proof to doubling spaces in Appendix~\ref{sec:doubling-analysis} by replacing shifted quadtrees with random 2-HSTs. 

\begin{theorem}\label{thm:net-cost}
Fix $t>1$. Suppose the servers and requests lie in Euclidean space $\mathbb R^d$ for a fixed integer $d\ge2$, and let $k$ be the number of distinct server sites. Then
\begin{equation}\label{eq:net-cost-target}
  \sum_{i=1}^{n}\phi_i\le K_1\,k^{1-1/d}\,\OPT.
\end{equation},
where $K_1$ depends only on $d, t$. Consequently, RM is $O(k^{1-1/d})$-competitive.
\end{theorem}

\noindent\textbf{The shifted quadtree.}
Fix the request sequence and translate the server and request locations into $[0,L]^d$ for a sufficiently large power of two $L$. Choose $u$ uniformly from $[0,L]^d$ and recursively divide the root cube $[0,2L]^d-u$ into $2^d$ congruent subcubes~\cite{raghvendra2020quadtree}. A level-$i$ cell has side length $2^i$.

\noindent\textbf{Assigning the optimal balls.}
Let $A$ be the smallest power of two at least $4d$, and choose $L$ large enough that $Ar_B\le L$ for every optimal ball. For each $B=B(c_B,r_B)$, consider the level $i$ with $2^i=Ar_B$. Discard $B$ if the Euclidean ball of radius $r_B$ around $c_B$ meets a grid boundary at this level. Otherwise, retain $B$ and assign it to the unique cell containing it. Write $\mathcal R$ for the retained balls.

\begin{lemma}[Expected weight of the retained balls]\label{lem:retained-weight}
The retained balls carry at least half the total weight in expectation.
\begin{equation}\label{eq:retained-mass}
  \mathbb E\!\left[\sum_{B\in\mathcal R}\Phi_B\right]\ge\tfrac12\sum_B\Phi_B.
\end{equation}
\end{lemma}
\begin{proof}
Fix a ball $B$ at its assigned level $i$. If $B$ is discarded, some coordinate of $c_B$ is at distance at most $r_B$ from a level-$i$ grid hyperplane perpendicular to that coordinate axis. Since $2^i$ divides $L$, the shift is uniform modulo $2^i$ in each coordinate. A union bound over the $d$ coordinates gives $\Pr[B\notin\mathcal R]\le 2d r_B/2^i=2d/A\le 1/2$. Multiplying by each ball's weight and summing the retention probabilities gives~\eqref{eq:retained-mass}.
\end{proof}

\noindent\textbf{The excluded descendant.}
Fix the shift, and let $\mathcal R$ be the retained balls. Write $m(V)=|V\cap S_0|$ and set $h=\lceil\log_2(\sqrt d\, A/\eta_t)\rceil$, where $\eta_t$ is the constant in Lemma~\ref{lem:optimal-balls}. For each level-$i$ cell $V$ receiving a ball, choose a descendant $D(V)$ at level $i-h$ with the largest number of server sites, breaking ties arbitrarily. Every other descendant $U$ of $V$ at that level satisfies
\begin{equation}\label{eq:half-sites}
  2m(U)\le m(U)+m(D(V))\le m(V),
\end{equation}
since $U$ and $D(V)$ are disjoint. All balls assigned to $V$ have radius $r=2^i/A$. Thus $\diam(D(V))\le \sqrt d\,2^{i-h}\le\eta_t r$, and Lemma~\ref{lem:optimal-balls} allows us to exclude the optimal edges lying entirely in $D(V)$.

\begin{lemma}[Charging the retained balls to the optimal matching]\label{lem:retained-upper}
\begin{equation}\label{eq:retained-upper}
  \sum_{B\in\mathcal R}\Phi_B\le K_2\,k^{1-1/d}\,w(\Mopt).
\end{equation}
\end{lemma}
\begin{proof}
For each retained ball $B$ assigned to $V$, charge $K_0 m_B^{1-1/d}w(e)$ to each edge $e\in\Mopt$ with both endpoints in $B$ and at least one outside $D(V)$. By Lemma~\ref{lem:optimal-balls}, the sum of these charges covers $\Phi_B$.

Fix an optimal edge $e=(r',s)$ and consider a cell $V$ with a ball charging $e$. The balls assigned to $V$ have a common radius $r$. Those charging $e$ have centers within distance $r$ of the server site of $s$, and their centers are $r/16$-separated by Claim~\ref{clm:optimal-ball-separation}. The open Euclidean balls of radius $r/32$ about these centers are disjoint and lie in a ball of radius $33r/32$ around the server endpoint. Comparing volumes bounds their number by $L_d=33^d$. For each of them $S_B\subseteq V\cap S_0$, so their combined charge to $e$ is at most $K_0 L_d\,m(V)^{1-1/d}w(e)$.

Group the levels by their indices modulo $h$. In one class, list the cells with a ball charging $e$ as $V_1,\ldots,V_q$, from coarsest to finest. These cells form a chain since each contains both endpoints of $e$. We claim that $m(V_{j+1})\le m(V_j)/2$. The cells are at least $h$ levels apart, so $V_{j+1}$ lies in a descendant $U$ exactly $h$ levels below $V_j$. Both endpoints of $e$ lie in $U$. Yet a ball at $V_j$ charged $e$, so at least one endpoint lies outside $D(V_j)$. Hence $U\ne D(V_j)$, and~\eqref{eq:half-sites} gives $m(V_{j+1})\le m(U)\le m(V_j)/2$.

Since $m(V_1)\le k$ in each nonempty class, the total charge to $e$ over all $h$ classes is at most
\[
  hK_0 L_d\,w(e)\sum_{j\ge0}(k/2^j)^{1-1/d}
  =\frac{hK_0 L_d}{1-2^{-(1-1/d)}}\,k^{1-1/d}w(e).
\]

Since the charges cover the weight of every retained ball, summing over $e\in\Mopt$ gives the lemma.
\end{proof}

\begin{proof}[Proof of Theorem~\ref{thm:net-cost}]
Combining Lemmas~\ref{lem:retained-weight} and~\ref{lem:retained-upper} gives
\[
  \sum_B\Phi_B\le 2\,\mathbb E\!\left[\sum_{B\in\mathcal R}\Phi_B\right]
  \le 2K_2\,k^{1-1/d}\,\OPT.
\]
By~\eqref{eq:ball-conservation}, the requests outside $H$ contribute at most $(16t+1)\OPT$. Adding their contribution gives~\eqref{eq:net-cost-target}. Lemma~\ref{lem:net-cost-bridge} bounds RM's cost by $2\sum_i\phi_i/(t-1)$. 
\end{proof}

\subsection{The case \texorpdfstring{$d=1$}{d=1}}\label{sec:dimension-one}

\begin{theorem}\label{thm:dimension-one-net-cost}
Suppose the servers and requests lie on the Euclidean line.
For every fixed $t>1$,
$\sum_{i=1}^{n}\phi_i\le K_1\log_2^2(2k)\,\OPT$.
Consequently, RM is $O(\log^2(2k))$-competitive.
\end{theorem}

\begin{proof}
Fix an optimal ball of radius $r_B=4r$. At a contributing class
$H_j$, the representative sites lie in an interval of length $r/2$
and are more than $\lambda_j/(8t)$ apart. Their number is therefore
at most $1+4tr/\lambda_j\le16tr/\lambda_j$, where the last inequality
uses $\lambda_j<8tr/3$ from~\eqref{eq:ball-active-class}.
The $d=1$ argument in the proof of Lemma~\ref{lem:optimal-balls},
with this packing bound, gives
\[
\Phi_B\le K_0\log_2(2m_B)
             \bigl[\nu(B)-\nu(B\cap D)\bigr]
\qquad\text{whenever }\diam(D)\le\eta_t r_B.
\]

Apply the shifted-quadtree construction above with $d=1$, so its
cells are intervals. The retention estimate and the choice of
$D(V)$ remain unchanged, and $h$ depends only on $t$.
For each retained ball $B$ at $V$, charge
$K_0 \log_2(2m_B)w(e)$ to every optimal edge with both endpoints in
$B$ and at least one outside $D(V)$. The local bound covers $\Phi_B$.

The balls at a cell $V$ have a common radius $r_B$.
By Claim~\ref{clm:optimal-ball-separation}, the centres of those
charging a fixed edge $e$ are $r_B/16$-separated and lie within
distance $r_B$ of its server endpoint. There are therefore at most
$L_1=33$ such balls. Since $m_B\le m(V)$, their total charge to $e$
is at most $K_0 L_1\log_2(2m(V))w(e)$.

Fix $e$ and one class of levels modulo $h$. Let
$V_0,\ldots,V_{q-1}$ be its charging cells in this class, ordered
from coarsest to finest. The halving argument in the proof of
Lemma~\ref{lem:retained-upper} gives $m(V_j)\le k/2^j$.
Each charging cell contains the server endpoint of $e$, so
$m(V_j)\ge1$. Hence $q\le1+\lfloor\log_2 k\rfloor$, and
\[
\sum_{j=0}^{q-1}\log_2(2m(V_j))
\le\sum_{j=0}^{\lfloor\log_2 k\rfloor}\log_2(2k/2^j)
\le\log_2^2(2k).
\]
Summing over the $h$ classes and all optimal edges gives
\[
\sum_{B\in\mathcal R}\Phi_B
\le h K_0 L_1\log_2^2(2k)\,\OPT
\le K_2\log_2^2(2k)\,\OPT.
\]
Finally, Lemma~\ref{lem:retained-weight}
and~\eqref{eq:ball-conservation} imply
\[\sum_{i=1}^{n}\phi_i
\le(16t+1)\OPT+
  2\,\mathbb E\!\left[\sum_{B\in\mathcal R}\Phi_B\right]
 \le K_1 \log_2^2(2k)\,\OPT.
\]
Lemma~\ref{lem:net-cost-bridge} gives the competitive ratio.
\end{proof}

\section{Proof of the Core Exclusion Property}

We recall the primal--dual properties of RM, prove core exclusion, and
apply it to the representative chosen in Section~\ref{sec:rm}.


\noindent\textbf{Primal--dual properties.}
A matching $N$ and dual weights $y$ on $R\cup S$ are $t$-feasible if
\begin{align}
  y(r)+y(s)&\le t\,d(r,s)
    &&\text{for every }(r,s)\in R\times S,\tag{D1}\label{eq:dual-D1}\\
  y(r)+y(s)&=d(r,s)
    &&\text{for every }(r,s)\in N.\tag{D2}\label{eq:dual-D2}
\end{align}
The primal--dual implementation of RM finds $P_i$ by running Dijkstra's
algorithm on the residual graph of $\Ms_{i-1}$~\cite{raghvendra2016}.
An edge outside the auxiliary matching is directed from request to server
and has length $t\,d(r,s)-y(r)-y(s)$. A matched edge is directed from server
to request and has length zero. The dual updates make the selected path
tight before augmentation. Each phase takes $O(n^2)$ time.

\begin{proposition}[\cite{raghvendra2016,nayyar2017}]\label{prop:rm-dual}
At every phase boundary, including before the first arrival, RM maintains
dual weights that are $t$-feasible with the current auxiliary matching and
satisfy
\begin{align}
  y(r)&=0,&&\text{for every request that has not arrived,}
    \tag{D3}\label{eq:dual-D3}\\
  y(s)&=0,&&\text{for every free server copy.}
    \tag{D4}\label{eq:dual-D4}
\end{align}

\end{proposition}

\noindent\textbf{Core exclusion.}
Fix an arrival prefix and let $\Ms$ be the current auxiliary matching.
For any request that has not yet arrived, the component containing it in
$\Mopt\oplus \Ms$ is an alternating path from that request to a free
server. In~\cite{nayyar2017}, it was shown that the total distance spanned
by such a path can be charged to the $\Mopt$-edges along that path.

The following lemma gives a localized
strengthening of this principle. For any chosen region $D$, the distance
spanned by any relevant subpath can still be charged to the $\Mopt$-edges
that do not lie entirely inside $D$, together with one additive term
proportional to $\diam(D)$. This lemma holds for any metric space and is central to the proof of lemma~\ref{lem:optimal-balls}.

\begin{lemma}\label{lem:core-exclusion}
Fix an arrival prefix, and let $\Ms$ be the current auxiliary matching.
Let $Q=(r_0,s_0,r_1,s_1,\ldots,r_m,s_m)$ be an alternating path in
$\Ms\oplus\Mopt$ from a future request $r_0$ to a currently free server
$s_m$, where $(r_i,s_i)\in\Mopt$, $\forall i=0,1,\ldots,m$ and
$(s_i,r_{i+1})\in \Ms$, $\forall i=0,1,\ldots,m-1$.
For any nonempty $D\subseteq X$ of finite diameter, define
\[
  U_D(Q):=\sum_{\substack{0\le i\le m\\\{r_i,s_i\}\nsubseteq D}}
                 d(r_i,s_i),
\]
the total weight of the optimal edges of $Q$ not contained entirely in
$D$. Then $\forall z\in V(Q)$,
\begin{equation}\label{eq:core-exclusion}
  d(r_0,z)\le 2(t+1)U_D(Q)+(2t+1)\diam(D).
\end{equation}
\end{lemma}

\begin{proof}
Consider the arrival prefix fixed in the statement. Let $M^\ast$ be
the auxiliary matching and $y$ the $t$-feasible dual weights maintained
by RM (Proposition~\ref{prop:rm-dual}) after this prefix. Set
$\Delta:=\operatorname{diam}(D)$, and call an optimal edge $(r_i,s_i)$
a \emph{core edge} if $\{r_i,s_i\}\subseteq D$.
Conditions \eqref{eq:dual-D1} and \eqref{eq:dual-D2} give
\begin{align*}
y(r_i)+y(s_i)&\le t\,d(r_i,s_i) &&(0\le i\le m),\\
y(s_i)+y(r_{i+1})&=d(s_i,r_{i+1}) &&(0\le i<m).
\end{align*}

Suppose first that $Q$ contains no core edge. Summing the first
family and subtracting the second gives
\begin{align*}
&t\sum_{i=0}^{m}d(r_i,s_i)
-\sum_{i=0}^{m-1}d(s_i,r_{i+1})\\
&\quad\ge
\sum_{i=0}^{m}\bigl(y(r_i)+y(s_i)\bigr)
-\sum_{i=0}^{m-1}\bigl(y(s_i)+y(r_{i+1})\bigr)\\
&\quad=y(r_0)+y(s_m)=0.
\end{align*}
The last equality follows from \eqref{eq:dual-D3}--\eqref{eq:dual-D4}, since
$r_0$ is a future request and $s_m$ is free. Here
$U_D(Q)=\sum_{i=0}^{m}d(r_i,s_i)$, so
$w(Q)\le (t+1)U_D(Q),$
which is stronger than the claimed bound.

Now suppose that $Q$ contains core edges, and let $p$ and $q$ index
the first and last such edges. Let $Q_{\mathrm{pre}}$ be the subpath
from $r_0$ to $r_p$ and $Q_{\mathrm{suf}}$ the subpath from $s_q$ to
$s_m$. Telescoping the dual invariants (D1) and (D2) as above on the
two subpaths and applying \eqref{eq:dual-D1} to the shortcut edge $(r_p,s_q)$
yields the following inequalities.
\begin{align}
t\sum_{i=0}^{p-1}d(r_i,s_i)
-\sum_{i=0}^{p-1}d(s_i,r_{i+1})
&\ge y(r_0)-y(r_p),\\
t\,d(r_p,s_q)
&\ge y(r_p)+y(s_q),\\
t\sum_{i=q+1}^{m}d(r_i,s_i)
-\sum_{i=q}^{m-1}d(s_i,r_{i+1})
&\ge y(s_m)-y(s_q).
\end{align}
Adding these inequalities and using $y(r_0)+y(s_m)=0$ yields
\begin{align*}
&\sum_{i=0}^{p-1}d(s_i,r_{i+1})
+\sum_{i=q}^{m-1}d(s_i,r_{i+1})\\
&\quad\le
t\left(
\sum_{i=0}^{p-1}d(r_i,s_i)
+d(r_p,s_q)
+\sum_{i=q+1}^{m}d(r_i,s_i)
\right)\\
&\quad\le t\bigl(U_D(Q)+\Delta\bigr),
\end{align*}
since all the optimal edges in the two summation terms are non-core
edges and $d(r_p,s_q)\le\Delta$. Set
$B_D:=(t+1)U_D(Q)+t\Delta$. The preceding bound implies
$w(Q_{\mathrm{pre}})+w(Q_{\mathrm{suf}})\le B_D,$
and hence each subpath has length at most $B_D$.

Let $a<b$ index two consecutive core edges, and let $Q_{a,b}$ be the
subpath from $s_a$ to $r_b$. It contains no core edge. Summing
\eqref{eq:dual-D2} over its auxiliary edges and \eqref{eq:dual-D1} over its
optimal edges gives
\begin{align*}
\sum_{i=a}^{b-1}d(s_i,r_{i+1})
&=\sum_{i=a}^{b-1}\bigl(y(s_i)+y(r_{i+1})\bigr),\\
t\sum_{i=a+1}^{b-1}d(r_i,s_i)
&\ge\sum_{i=a+1}^{b-1}\bigl(y(r_i)+y(s_i)\bigr).
\end{align*}
Subtracting the second inequality from the first and applying
\eqref{eq:dual-D1} to $(r_b,s_a)$ gives
\[
\sum_{i=a}^{b-1}d(s_i,r_{i+1})
-t\sum_{i=a+1}^{b-1}d(r_i,s_i)
\le y(s_a)+y(r_b)
\le t\,d(s_a,r_b)\le t\Delta.
\]
All optimal edges of $Q_{a,b}$ contribute to $U_D(Q)$; therefore
$w(Q_{a,b})\le (t+1)U_D(Q)+t\Delta=B_D.$

Since $Q_{\mathrm{pre}}$ joins $r_0$ to $r_p\in D$,
$d(r_0,r_p)\le w(Q_{\mathrm{pre}})\le B_D$.

Fix $z\in V(Q)$. If $z$ is an endpoint of a core edge, set
$v_z=z$. Otherwise, define
\[
v_z:=
\begin{cases}
r_p, & z\in V(Q_{\mathrm{pre}}),\\
s_q, & z\in V(Q_{\mathrm{suf}}),\\
s_a, & z\in V(Q_{a,b})
       \text{ for consecutive core indices }a<b.
\end{cases}
\]
In every case, $v_z\in D$, and the subpath from $z$ to $v_z$ lies
in a subpath whose length is at most $B_D$. Thus
$d(z,v_z)\le B_D$. Since $r_p,v_z\in D$, we also have
$d(r_p,v_z)\le\Delta$. Therefore
\begin{align*}
d(r_0,z)
&\le d(r_0,r_p)+d(r_p,v_z)+d(v_z,z)\\
&\le 2B_D+\Delta=2(t+1)U_D(Q)+(2t+1)\Delta
\end{align*}

\end{proof}

\subsection{Proof of Lemma~\ref{lem:optimal-balls}}
\begin{proof}
Fix an optimal ball $B$ with radius $r_B=4r$ and selected set
$\Cs_r$. Recall that $q_B=|\Cs_r|$ and $m_B=|S_B|$.
Let $D\subseteq X$ satisfy
$\diam(D)\le r/[8(2t+1)]$.

\noindent\textbf{Lower bound on optimal cost.}
For each $i\in \Cs_r$, the path $Q_i$ is contained in $B$,
its reach satisfies $\rho_i\ge r$, and some vertex
$z\in V(Q_i)$ satisfies $d(r_i,z)>2\rho_i/3$.
For nonempty $D$, Lemma~\ref{lem:core-exclusion} gives
\[
2(t+1)U_D(Q_i)
\ge d(r_i,z)-(2t+1)\diam(D)
>2r/3-r/8>r/4.
\]
The paths indexed by $\Cs_r$ are vertex-disjoint by
Proposition~\ref{prop:optimal-path-disjointness}, so their
labelled optimal edges are distinct. Every edge counted by
$U_D(Q_i)$ has both endpoints in $B$ and at least one outside
$D$. Summing over the selected paths yields
\begin{equation}\label{eq:available-opt}
\nu(B)-\nu(B\cap D)\ge\frac{q_Br}{8(t+1)}.
\end{equation}
For $D=\varnothing$, apply the same argument with
$D=\{c_B\}$. Optimal edges internal to this singleton have
zero cost, so~\eqref{eq:available-opt} remains valid.

\noindent\textbf{Upper bound on net cost.}
For each net-cost class $H_j$, let $N_j:=|H_j\cap G_B|$.
If $N_j>0$, the reach bound established for hard requests gives
$\frac{3\lambda_j}{4t}<\rho_i<2r$
for some $i\in H_j\cap G_B$. Hence every contributing class
satisfies
\begin{equation}\label{eq:ball-active-class}
\lambda_j<\frac{8tr}{3}.
\end{equation}

Each set $C_r$ contributing to $G_B$ has at most $q_B$ indices.
Within a fixed class $H_j$, their representative sites are
distinct and more than $\lambda_j/(8t)$ apart. These sites
belong to $S_B$ and lie within $r/4$ of $c_B$.
Applying~\eqref{eq:packing} and $16tr/\lambda_j>6$ therefore gives
\begin{equation}\label{eq:ball-class-count}
N_j\le q_B\min\left\{
m_B,\left(\frac{16tr}{\lambda_j}\right)^d
\right\}.
\end{equation}

Since every request in $H_j$ has net cost less than
$2\lambda_j$,

$\Phi_B\le2\sum_j\lambda_jN_j.$
Set $\tau:=tr\,m_B^{-1/d}$. 
We first bound the contribution from classes with $\lambda_j\le\tau$.
Since successive values of $\lambda_j$ differ by a factor of two,
The values $\lambda_j$ increase
by factors of two, so
\[
2\sum_{\lambda_j\le\tau}\lambda_jN_j
\le4q_Bm_B\tau
=4tq_Br\,m_B^{1-1/d}.
\]
It remains to bound the contribution from $\lambda_j>\tau$. Choose $K_3 >0$ sufficiently large and set $K_0:=8(t+1)K_3$.

\noindent\textbf{Case $d>1$.}
By~\eqref{eq:ball-class-count},

\[
2\sum_{\lambda_j>\tau}\lambda_jN_j
\le
2\cdot16^d q_B(tr)^d
\sum_{\lambda_j>\tau}\lambda_j^{1-d}\
\le
\frac{2\cdot16^d t}{1-2^{1-d}}\,
q_Br\,m_B^{1-1/d}.
\]
Together with the bound for $\lambda_j\le\tau$, this gives
$\Phi_B\le K_3\,q_Br\,m_B^{1-1/d}.$

\noindent\textbf{Case $d=1$.}
Here $\tau=tr/m_B$. Each contributing class with
$\lambda_j>\tau$ contributes at most $32tq_Br$.
By~\eqref{eq:ball-active-class}, these classes satisfy
$\frac{tr}{m_B}<\lambda_j<\frac{8tr}{3}.$
There are at most $1+\log_2(8m_B/3)$ such classes.
Consequently,
\[
\Phi_B\le4tq_Br
 +32tq_Br\bigl(1+\log_2(8m_B/3)\bigr)
\le K_3 q_Br\log_2(2m_B).
\]

In both cases, \eqref{eq:available-opt} gives
$q_Br\le8(t+1)\bigl[\nu(B)-\nu(B\cap D)\bigr].$
Substitution proves the stated bounds.
\end{proof}



\bibliography{references} 

\section{AI Statement}

The authors developed the main ideas of the analysis, based on the spatial
distribution of edges and packing arguments. We used GPT-5.6 Sol
and subsequently GPT-Astra 6 to help formalize the arguments, then
substantially revised and simplified the proofs and exposition.
We take full responsibility for the correctness of the paper.

\appendix
\section{Online transportation in doubling metrics}
\label{sec:doubling-analysis}

We extend the quadtree argument to an ambient metric space $X$ of doubling dimension at most $d$. We build a random $2$-HST on $S_0$ and extend its cells to request locations, preserving the retention and diameter bounds used above.

\begin{theorem}\label{thm:doubling-net-cost}
Suppose the ambient metric space $X$ has doubling dimension at most a fixed $d>1$. For every fixed $t>1$ and every request sequence, $\sum_{i=1}^n\phi_i\le C k^{1-1/d}\OPT$. Consequently, RM is $O(k^{1-1/d})$-competitive.
\end{theorem}

\noindent\textbf{The $2$-HST on server locations.}
The induced metric on $S_0$ has doubling dimension at most $2d$: cover an ambient radius-$L$ ball by at most $2^{2d}$ radius-$L/4$ balls and recenter each occupied ball at a server site, obtaining radius-$L/2$ covers. Use Talwar's random split tree on $S_0$~\cite{talwar2004}. Write $Q_i(s)$ for the level-$i$ cell of server site $s$. The cells are nested and have diameter at most $2^{i+1}$. By the ball-cut bound of Cohen-Addad, Feldmann, and Saulpic~\cite[Lemma~II.3]{cohenaddad2019}, summed over levels $j\ge i$, there is a constant $b_d\ge1$ depending only on $d$ such that
\begin{equation}\label{eq:server-hst-padding}
 \Pr\!\left[B(s,r)\cap S_0\nsubseteq Q_i(s)\right]\le b_d r/2^i.
\end{equation}
We may repeat the root at coarser levels and singleton cells at finer levels to include all scales used below.

\noindent\textbf{Extending the cells to requests.}
For each location $x\in X$, fix a nearest server site $s_x$, choosing the same site at every level. At level $i$, add $x$ to $Q_i(s_x)$ if $d(x,s_x)\le 2^i$. Otherwise, give $x$ its own singleton cell. Write $P_i(x)$ for the resulting cell. A point that joins its server's cell at level $i$ stays with that server at every coarser level, so the extended cells are nested. Each has diameter at most $2^i+2^{i+1}+2^i=4\cdot 2^i$ in the original metric. Restricted to the finite input locations, the tree is a $2$-HST with internal cells labelled by scale and singleton leaves labelled zero. Choose the top scale large enough to contain all input locations in the root and include all scales used below. This assignment defines cells for the analysis only. RM uses the original requests and distances.

\noindent\textbf{Assigning the optimal balls.}
Let $A$ be the smallest power of two at least $4b_d$. Assign $B=B(c_B,r_B)$ to $P_i(c_B)$ at the level $2^i=Ar_B$ if the entire ball lies in this cell. Denote the retained balls by $\mathcal R$.

\begin{lemma}[Expected weight of the retained balls]\label{lem:hst-retained}
In the extended $2$-HST, $\mathbb E[\sum_{B\in\mathcal R}\Phi_B]\ge\tfrac12\sum_B\Phi_B$.
\end{lemma}
\begin{proof}
Fix $B$ and write $s=c_B$ and $r=r_B$. Each $x\in B$ satisfies $d(x,s_x)\le d(x,s)\le r\le 2^i$, so it joins the cell of $s_x$ at the assigned level. Also $d(s,s_x)\le d(s,x)+d(x,s_x)\le 2r$. Thus $B$ is retained whenever $Q_i(s)$ contains $B(s,2r)\cap S_0$. By~\eqref{eq:server-hst-padding} the probability of discarding $B$ is at most $2b_d r/2^i=2b_d/A\le1/2$. Summing the expected retained weights proves the lemma.
\end{proof}

\noindent\textbf{The excluded descendant.}
Set $h=\lceil\log_2(4A/\eta_t)\rceil$. For each level-$i$ cell $V$ receiving balls, let $D(V)$ be a descendant at level $i-h$ containing the most distinct server sites. Write $m(V)=|V\cap S_0|$. Every other descendant $U$ at that level has $m(U)\le m(V)/2$, since $m(U)\le m(D(V))$ and the two descendants are disjoint. The extended cell $D(V)$ has diameter at most $4\cdot 2^{i-h}\le\eta_t r_B$ for every ball assigned to $V$.

\begin{lemma}[Charging the retained balls to the optimal matching]\label{lem:hst-charging}
For every realization of the extended $2$-HST,
$\sum_{B\in\mathcal R}\Phi_B\le C'k^{1-1/d}w(\Mopt)$.
\end{lemma}
\begin{proof}
Apply Lemma~\ref{lem:optimal-balls} to each retained ball $B$ with $D=D(V)$ and use the charges in the proof of Lemma~\ref{lem:retained-upper}. At a cell $V$, the balls charging a fixed optimal edge $e$ all have radius $r=2^i/A$. By Claim~\ref{clm:optimal-ball-separation}, their centers are $r/16$-separated server sites within distance $r$ of the server endpoint of $e$. The ambient packing bound~\eqref{eq:packing} therefore bounds the charge at $V$ by $K128^d\,m(V)^{1-1/d}w(e)$.

Within one class of levels modulo $h$, let $V'$ be the next finer cell charging $e$ after $V$. The descendant of $V$ at depth $h$ containing $V'$ contains both endpoints of $e$. Since a ball at $V$ charged $e$, at least one endpoint lies outside $D(V)$. Hence $m(V')\le m(V)/2$. As in Lemma~\ref{lem:retained-upper}, summing the charges in this class gives a factor of at most $\sum_{j\ge0}(k/2^j)^{1-1/d}$. Summing over the $h$ classes and all optimal edges proves the bound.
\end{proof}

\begin{proof}[Proof of Theorem~\ref{thm:doubling-net-cost}]
Lemmas~\ref{lem:hst-retained} and~\ref{lem:hst-charging} give
\[
  \sum_B\Phi_B\le2\,\mathbb E\!\left[\sum_{B\in\mathcal R}\Phi_B\right]
  \le 2C'k^{1-1/d}\OPT.
\]
Equation~\eqref{eq:ball-conservation} adds at most $(16t+1)\OPT$ for the remaining requests. Lemma~\ref{lem:net-cost-bridge} now gives the $d>1$ case of Theorem~\ref{thm:main}.
\end{proof}

\noindent\textbf{The case $d=1$.}
Apply the same hierarchy and retention argument with $d=1$.
For each retained ball $B$ at $V$, charge $K\log_2(2k)w(e)$ to
each optimal edge with both endpoints in $B$ and at least one outside $D(V)$.
Lemma~\ref{lem:optimal-balls} and $m_B\le k$ show that these charges
cover $\Phi_B$. By~\eqref{eq:packing} and
Claim~\ref{clm:optimal-ball-separation}, at most $128$ balls at a
cell charge a fixed edge. Within each class of levels modulo $h$,
the same halving argument gives at most
$1+\lfloor\log_2 k\rfloor$ charging cells, since each contains at
least one server site. Thus
\[
\sum_{B\in\mathcal R}\Phi_B
\le128Kh\bigl(1+\lfloor\log_2 k\rfloor\bigr)
       \log_2(2k)\OPT
\le C'\log_2^2(2k)\OPT.
\]
Retention,~\eqref{eq:ball-conservation}, and
Lemma~\ref{lem:net-cost-bridge} give the $d=1$ case of
Theorem~\ref{thm:main}.

\end{document}